\documentclass[letterpaper]{article}

\usepackage[T1]{fontenc}

\usepackage{geometry}
\usepackage[
  backend=biber,
  style=chem-acs,
  articletitle=true
]{biblatex}
\DeclareSourcemap{
  \maps[datatype=bibtex]{
    \map{
      \step[fieldset=abstract, null]
    }
  }
}

\usepackage{graphicx}
\usepackage{float}
\newfloat{scheme}{htbp}{los}
\floatname{scheme}{Scheme}
\floatname{chart}{Chart}
\newfloat{graph}{htbp}{loh}
\usepackage{amsmath,amssymb}
\usepackage{setspace}
\usepackage{chemformula} 
\usepackage[version = 4]{mhchem} 

\usepackage{authblk}
\author[1]{Justin~Tahmassebpur*}
\author[2]{Mariel~Tader}
\author[3]{Ethan~Flanagan}
\author[3]{H\'ector~Abruña}
\author[3]{Geoffrey~W.~Coates}
\author[2]{Tom\'as~Arias}
\affil[1]{Department of Applied and Engineering Physics, Cornell University, Ithaca, NY, 14853, USA}
\affil[2]{Department of Physics, Cornell University, Ithaca, NY, 14853, USA}
\affil[3]{Department of Chemistry and Chemical Biology, Cornell University, Ithaca, NY, 14853, USA}

\title{First-Principles Inverse Design of Block Copolymer Anion Exchange Membranes}
\date{*Email: jt577@cornell.edu}

\begin{document}

\maketitle


\begin{abstract}
High-performance anion exchange membranes must combine fast hydroxide transport with mechanical strength, but improving one often worsens the other. We present an inverse-design workflow that starts from this macroscopic trade-off and works backward to identify (i) the microstructures that best balance transport and rigidity, (ii) the thermodynamic parameters that achieve those microstructures for triblock copolymers, and (iii) the monomer chemistries and degrees of polymerization most likely to realize them. The approach correctly predicts experimentally observed trends and provides a practical route to design new membranes without trial-and-error experimentation and semiempirical fitting to simplified models.
\end{abstract}

\section{Introduction}

Multiphase polymeric materials underpin a vast array of functional applications—ranging from structural composites \cite{diaz2023composites} and dielectric films \cite{samant2016capacitor} to separation membranes \cite{sproncken2024separation} and nanomedicines \cite{cabral2018nanomedicine}—by virtue of their ability to self‐assemble into well‐defined microstructures that confer distinct transport, mechanical, and chemical domains. A predictive understanding of these materials demands a seamless translation of molecular interactions and thermodynamic driving forces at the nanoscale into continuum‐level properties such as conductivity, elasticity, and permeability \cite{fredrickson2006equilibrium}. Conventional design workflows often rely on costly experiments at each scale, impeding rapid exploration of new chemistries and architectures \cite{macbeth2025triblock}. A truly first‐principles multiscale framework—linking quantum‐chemical calculation of interaction parameters, statistical mechanics simulations of equilibrium morphologies, and effective‐medium homogenization of macroscopic behavior—can overcome these limitations and enable predictive materials design across chemistries and length scales. To illustrate this approach, we apply it here to alkaline anion exchange membranes.

Anion exchange membranes (AEMs) are essential for emerging clean‐energy devices—particularly alkaline fuel cells and electrolyzers—where efficient hydroxide transport and mechanical robustness under alkaline conditions determine performance and durability \cite{hallinan2013electrolytes,macbeth2025triblock}. In AEMs, ionic conductivity occurs within hydrophilic microdomains, while mechanical integrity relies on hydrophobic backbone segments that resist swelling and degradation \cite{macbeth2025triblock,irwin2016structure,choi2013network}. Optimizing conductivity and stability thus requires understanding how molecular interactions dictate mesoscale morphology, which in turn controls macroscopic properties.

The Flory–Huggins parameter $\chi$ governs block incompatibility and ultimately the microphase‐separated morphology \cite{fredrickson2006equilibrium}. Experimental determination of $\chi$—via scattering or DSC measurements—often suffers from substantial uncertainty \cite{garnier2016beware}. Atomistic or coarse‐grained molecular dynamics can compute $\chi$ more consistently but remains expensive when screening many AEM candidates \cite{sherck2021molecularly,li2024accelerated}. Recent machine learning models predict $\chi$ from limited datasets but depend heavily on training coverage and may not generalize to novel block sequences \cite{aoki2023multitask,nistane2022estimation}. As a result, many studies assume $\chi$ from experiment or empirical correlations, limiting predictive power for new AEM chemistries \cite{bates2012multiblock,chantawansri2007sphere}.

Self‐consistent field theory (SCFT) reliably maps $\chi$ and block composition to equilibrium morphologies—gyroid, lamellar, cylinders, etc.—using mean‐field approximations \cite{fredrickson1999screening,arora2016scft}. Advances in numerical methods (pseudo‐spectral solvers with Anderson mixing, unit‐cell relaxation) have enabled precise calculations of complex phases—including ABC triblocks—with high efficiency \cite{ranjan2008pseudospectral,arora2017accelerating,tyler2003varunitcell,tsai2022pso,arora2016scft,matsen2009fast}. Parallelized implementations allow screening large parameter spaces \cite{sides2003parallel,case2021open}. However, SCFT alone yields only mesoscale structure; linking these structures to macroscopic conductivity and mechanics requires further homogenization.

Homogenization and effective‐medium approximations (EMA) connect SCFT‐predicted microstructures to bulk transport and mechanical properties \cite{geers2010homogenization,kornyshev1997electrophysical}. Finite‐difference or lattice‐Boltzmann methods quantify the effects of grain size and phase contrast on effective conductivity \cite{taleb2022assessing,luo2020macroscopic}. Random‐walk or kinetic Monte Carlo (kMC) on SCFT‐derived geometries capture solute diffusion through both equilibrium and nonequilibrium morphologies \cite{howard2020solute,cooper2023multiscale,shen2018diffusion}. Yet, most studies rely on prescribed microstructures without closing the loop back to molecular $\chi$.

Partial multiscale efforts include both bottom‐up workflows where atomistic MD parameterizes field‐theoretic models to predict phase behavior without experimental input \cite{li2024accelerated,sherck2021molecularly}, and also SCFT–kMC schemes for solute diffusion in triblock membranes \cite{cooper2023multiscale}. Proton‐exchange contexts have combined molecular dynamics and SCFT to determine morphologies \cite{wescott2006mesoscale}, and performed multi-physics simulations to obtain electro-chemical-hydro-mechanical behavior of membranes \cite{antonini2025computational}. However, a unified first‐principles framework specifically for AEMs—deriving $\chi$ from quantum chemistry, predicting SCFT morphologies, and using effective medium approximations to obtain macroscopic conductivity and elastic moduli—has not been demonstrated.

Here we introduce a novel design funnel that proceeds from morphology to polymer thermodynamics to chemistry, without empirical fitting. We first identify microstructures that optimally balance hydroxide transport and mechanical rigidity in hydrated AEMs, independent of any specific chemistry, by using numerical homogenization. We then determine where these target morphologies are thermodynamically stable in the five-dimensional ABC triblock SCFT design space $(\chi_{AB}N,\chi_{AC}N,\chi_{BC}N,f_A,f_C)$, where the $\chi$'s are the pairwise Flory-Huggins parameters among the different segments, $N$ is the polymer chain length, and the $f_i$ for $i\in\{A,B,C\}$ are the fractional lengths of each segment, which must sum to unity. Finally, we compute first-principles Flory--Huggins interaction parameters $\chi$ for candidate monomers using DFT together with COSMO--RS \cite{klamt2014polysolu,gerlach2022cosmors} and identify triblock chemistries whose predicted $\chi$ values and block fractions place them in targeted gyroid-stable regions. Many of the trends we predict are consistent with experimentally realized triblock AEMs \cite{macbeth2025triblock}.

\section{Results and discussion}
\label{sec:results}

\subsection{Morphology-level targets from cross-property bounds and topology optimization}
\label{sec:results:morphology}

\begin{figure*}[h!]
    \centering
    \includegraphics[width=0.99\linewidth]{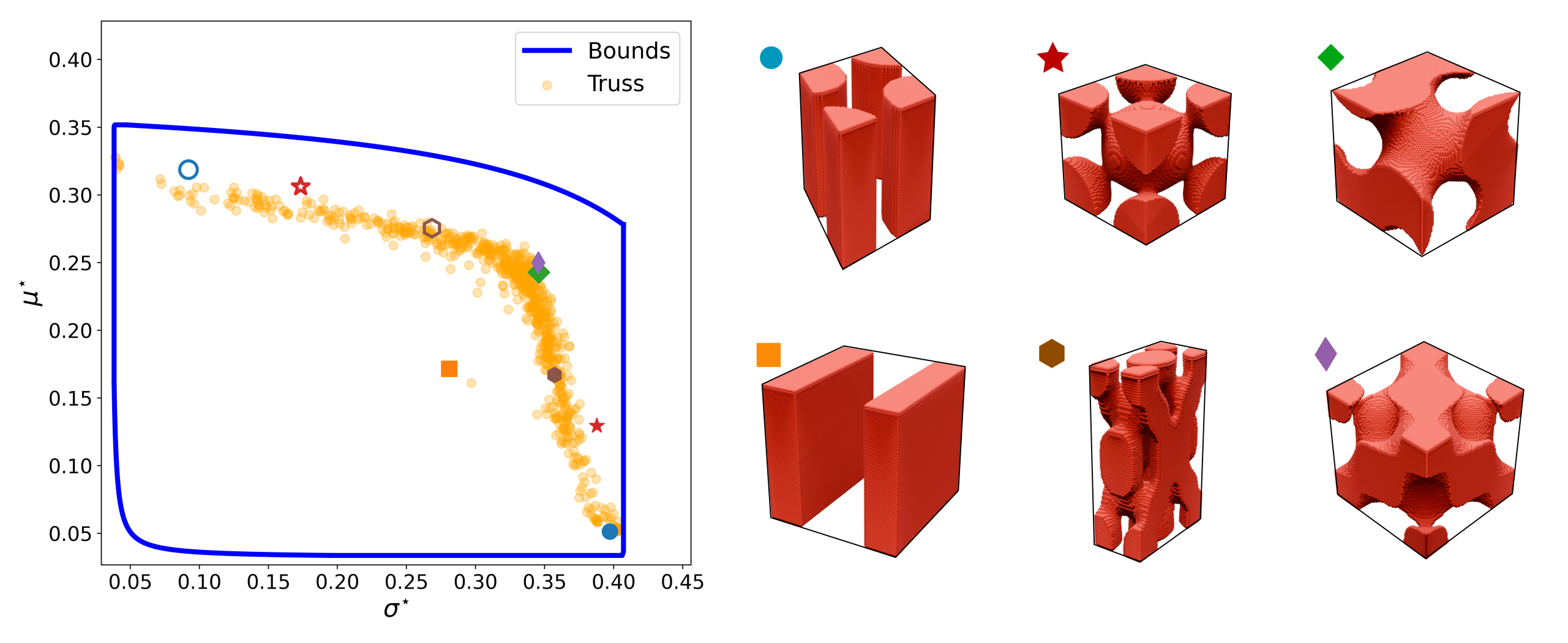}
    \caption{Rigorous bounds on the conductivity \(\sigma^\star\) and shear modulus \(\mu^\star\) for conductive (hydrophilic) volume fraction \(f=0.5\) (blue) together with topology-optimized microstructures (orange circles) for microscopic phase parameters \(\sigma_1=\mu_2=0.01\), \(\sigma_2=\mu_1=1.0\), and \(\kappa_1\approx \kappa_2\approx 2\). Markers indicate effective properties of canonical SCFT morphologies: hexagonal cylinders (teal circle), BCC spheres (red star), gyroid (green diamond), lamellae (orange square), O70 (brown hexagon), and diamond (purple diamond). Open markers denote phase-inverted variants of cylinders, BCC spheres, and O70. Rendered unit cells depict the hydrophobic (structural) phase; the complementary domain constitutes the hydrophilic (conductive) phase.}
    \label{fig:bounds}
\end{figure*}

AEM performance hinges on an inherent multi-objective trade-off: ionic conductivity increases with the connectivity and volume of the hydrated (hydrophilic) network, while mechanical integrity is maintained by a percolating hydrophobic matrix that resists swelling and deformation \cite{macbeth2025triblock,irwin2016structure,choi2013network}. To isolate the role of morphology in this trade-off, we compute effective conductivity \(\sigma^\star\) and effective elastic moduli for idealized two-phase microstructures representing hydrated AEM morphologies. We treat ion transport as occurring only in the hydrophilic channels, assigning a uniform isotropic conductivity \(\sigma=1\) to the conductive (hydrophilic) phase and \(\sigma\approx 0\) to the insulating (hydrophobic) phase, so that all reported conductivities are normalized by the bulk hydrophilic value. For mechanics, both phases are treated as isotropic solids: the water-swollen hydrophilic phase is taken to have negligible shear rigidity \((\mu\approx 0)\) while the structural hydrophobic phase is assigned \(\mu=1\). Typical polymers exhibit Poisson ratios \(\nu \in [0.30,0.50]\) \cite{mott2009poisson}, implying bulk-to-shear ratios \(\kappa/\mu \gtrsim 1\); accordingly we set \(\kappa=2\) for the hydrophobic phase. Since water's bulk modulus (\(\sim 2.2\)~GPa \cite{bahadori2009water}) lies within the range of common polymers (\(\sim 2\)--10~GPa \cite{warfield1970bulk}), we also set \(\kappa=2\) for the hydrophilic phase. This choice intentionally removes volumetric-stiffness contrast so that the morphology dependence is driven primarily by shear-modulus contrast, which is the dominant contrast between a swollen ionomeric network and a load-bearing hydrophobic backbone.

Figure~\ref{fig:bounds} situates common AEM-relevant morphologies within rigorous cross-property $\sigma^\star-\mu^\star$ bounds for isotropic two-phase media from~\cite{tahmassebpur2026translation}. In addition to these rigorous analytic upper bounds, we have also performed unit-cell topology optimization using the approach of~\cite{tahmassebpur2026translation}, enabling us to explore how close \emph{realizable} microstructures can approach the theoretical bound. The topology optimization uses an effective-medium approximation (EMA) on the unit cell to optimize the properties of the macroscopically isotropic membrane. We performed nearly \(1,000\)  optimizations initialized from a diverse library of truss-like seed structures \cite{abumualla2024truss}, generating an empirical envelope (orange circles) that represents the best trade-offs discovered within this design class, so that the true optimal Pareto front lies between the analytic and numerical results.

Two key conclusions follow from Fig.~\ref{fig:bounds}. First, despite extensive topology optimization, a noticeable gap remains between the empirical envelope and the rigorous bound, consistent with the expectation that extremal regimes may require highly hierarchical laminates or otherwise complex microstructures that are unlikely to be realized in polymer membranes \cite{torquato2002}. Second, when we evaluate canonical morphologies that are routinely observed in SCFT and experiments---hexagonal cylinders, BCC spheres, lamellae, gyroid, O70, and diamond---we find that bicontinuous triply periodic minimal-surface (TPMS) variants (gyroid and diamond) lie essentially on the frontier of the best topology-optimized trade-offs. In contrast, lamellae fall substantially below this frontier, exhibiting inferior simultaneous transport--mechanical performance at the same volume fraction.

This lamellae-versus-gyroid contrast is particularly important for AEM design. In \cite{macbeth2025triblock}, experimentally characterized triblock AEMs exhibit a clear performance preference for gyroid morphologies over lamellae. Our morphology-level analysis provides a mechanistic explanation: within the class of isotropic two-phase microstructures at fixed conductive fraction, gyroid-like bicontinuous networks can sustain both higher normalized conductivity \(\sigma^\star\) and higher shear modulus \(\mu^\star\) than lamellae, because they combine three-dimensional connectivity of the conductive phase with load-bearing continuity of the structural phase. Motivated by these bounds and by experimental trends \cite{macbeth2025triblock}, we therefore identify gyroid (and, where accessible, diamond) as principal morphology targets for high-performance AEMs.

\subsection{Where bicontinuous targets are stable in the ABC triblock phase space}
\label{sec:results:scft}

\begin{figure*}[h!]
    \centering
    \includegraphics[width=0.85\linewidth]{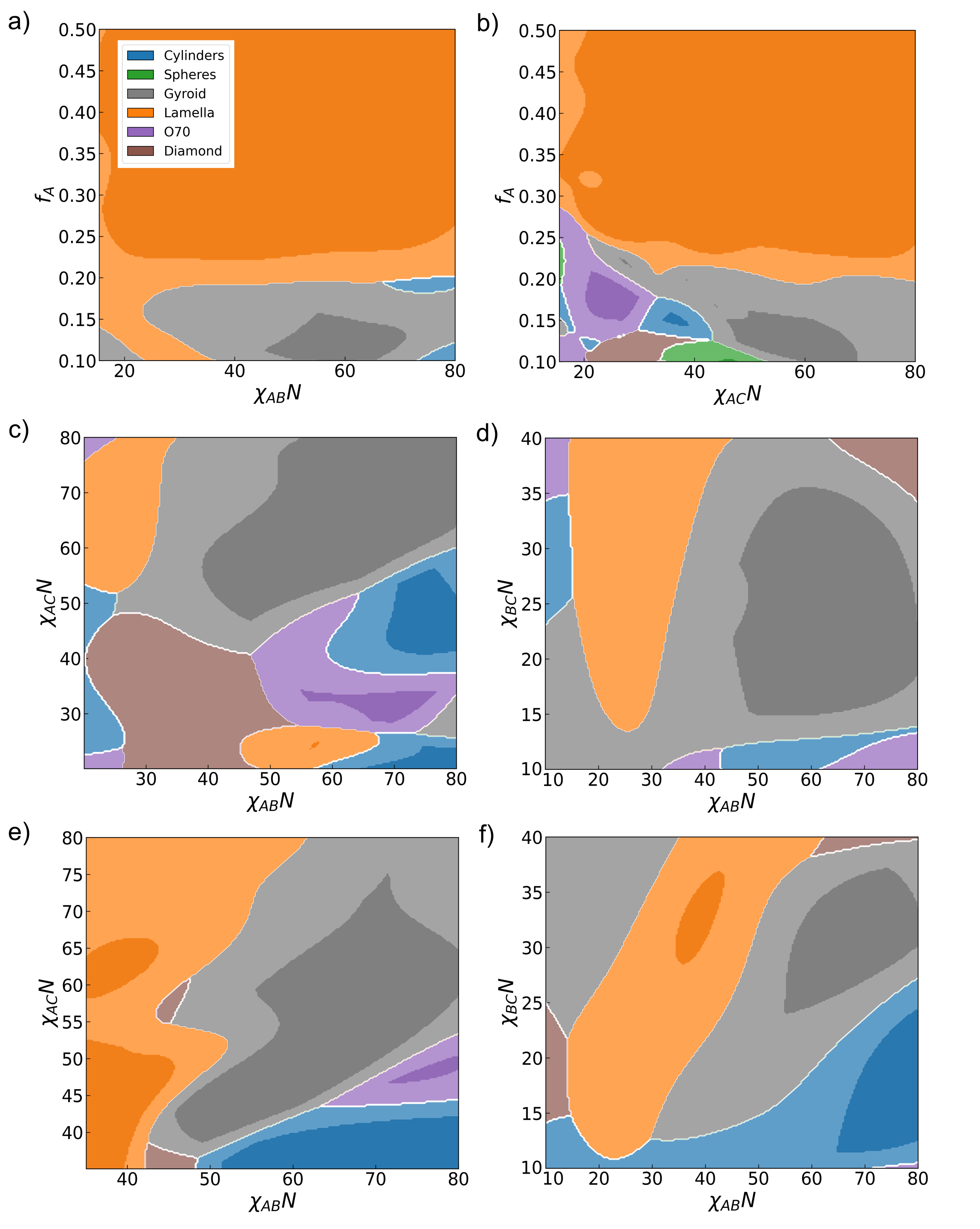}
    \caption{Representative two-dimensional slices through the five-dimensional ABC triblock design space explored by SCFT. Colors denote the predicted equilibrium morphology according to the lowest free energy among the six candidate morphologies considered. Darker shading indicates higher confidence (greater energetic separation relative to predicted uncertainty) that the colored phase is the equilibrium state. (a) Slice at fixed \(\chi_{AC}N=60\), \(\chi_{BC}N=15\), and \(f_C=0.35\), plotted over \((\chi_{AB}N,f_A)\). (b) Slice at fixed \(\chi_{AB}N=60\), \(\chi_{BC}N=15\), and \(f_C=0.35\), plotted over \((\chi_{AC}N,f_A)\). (c) Slice at fixed \(\chi_{BC}N=20\), \(f_A=0.12\), and \(f_C=0.33\), plotted over \((\chi_{AB}N,\chi_{AC}N)\). (d) Slice at fixed \(\chi_{AC}N=65\), \(f_A=0.12\), and \(f_C=0.33\), plotted over \((\chi_{AB}N,\chi_{BC}N)\). (e) Slice at fixed \(\chi_{BC}N=35\), \(f_A=0.12\), and \(f_C=0.47\), plotted over \((\chi_{AB}N,\chi_{AC}N)\). (f) Slice at fixed \(\chi_{AC}N=65\), \(f_A=0.12\), and \(f_C=0.47\), plotted over \((\chi_{AB}N,\chi_{BC}N)\).}
    \label{fig:phase_diagram}
\end{figure*}

Having identified bicontinuous triply periodic minimal-surface (TPMS) morphologies as near-optimal structure-level targets, we next determine where these morphologies are thermodynamically stable in ABC triblock copolymer phase space. We focus on the five-dimensional design variables
\(\{\chi_{AB}N,\chi_{AC}N,\chi_{BC}N,f_A,f_C\}\), with \(f_B=1-f_A-f_C\).
Because this space is too high-dimensional to map exhaustively on a dense grid, we assemble a large SCFT database and then build a surrogate machine-learning model to interpolate free energies and quantify uncertainty across the domain (details in the Supporting Information). In total, we performed over 50,000 SCFT calculations throughout the targeted non-frustrated region of parameter space, evaluating the free energies of six commonly observed morphologies: cylinders, spheres, lamellae, gyroid, O70, and diamond \cite{fredrickson2006equilibrium, arora2016scft}. We then fit a Gaussian process regressor to the free-energy landscape of each morphology and use the ensemble to predict phase stability throughout the domain, including uncertainty estimates that quantify where phase assignments are robust.

Figure~\ref{fig:phase_diagram} displays representative 2D slices through the resulting phase map. In all panels, the colored regions indicate the predicted stable morphology, and the darker shading highlights regions where the predicted phase is separated from the next-best phase by an amount that exceeds the local surrogate uncertainty (i.e., a robust stability region rather than a delicate near-degeneracy). Several consistent trends emerge.

Panels (a) and (b) reveal a robust transition from bicontinuous phases (e.g., gyroid) to lamellae as \(f_A\) increases. In particular, once \(f_A\gtrsim 0.25\), lamellae occupy a large fraction of the stable region. This trend directly aligns with the experimental observation in \cite{macbeth2025triblock} of a transition from gyroid to lamellar morphologies near \(f_A\simeq 0.25\) at similar \(f_C\) values. Combined with our morphology-level trade-off analysis, this provides a clear design constraint: large \(f_A\) values are disfavored both because they bias the equilibrium morphology toward lamellae and because lamellae underperform gyroid in the joint conductivity--shear-modulus trade-off \cite{macbeth2025triblock}.

Panels (c) and (d) focus on a representative low-\(f_A\) regime (\(f_A=0.12\)) at moderate conductive fraction (\(f_C\approx 0.33\)). Panel (c), which sweeps \((\chi_{AB}N,\chi_{AC}N)\) at fixed \(\chi_{BC}N=20\), shows a substantial region where gyroid is stable, indicating that sufficiently strong incompatibility between the structural block \(A\) and both other blocks promotes bicontinuous network formation. Panel (d) then illustrates how stability depends on \(\chi_{BC}N\): at fixed \(\chi_{AC}N\), gyroid persists for moderate \(\chi_{BC}N\), while excessively large or small \(\chi_{BC}N\) shifts the balance toward competing phases. Taken together, these slices indicate that gyroid stability is promoted by simultaneously large \(\chi_{AB}N\) and \(\chi_{AC}N\) with \(\chi_{BC}N\) in a low-to-moderate range.

From an application standpoint, increasing \(f_C\) tends to increase membrane conductivity, but it can also undermine mechanical integrity by reducing the fraction of the load-bearing hydrophobic network. Panels (e) and (f) examine a larger conductive fraction \(f_C=0.47\) at the same low \(f_A=0.12\). Panel (e) shows that stable bicontinuous regions persist for large values of \(\chi_{AB}N\) and \(\chi_{AC}N\). Panel (f) highlights that the \(\chi_{BC}N\) value must increase into a more moderate regime to retain bicontinuous stability at high \(f_C\). Thus, while bicontinuous targets remain accessible at elevated conductive fractions, the thermodynamic requirements become more stringent, constraining the chemistry search.

Across the explored design region, the phase map supports a compact design rule for accessing robust gyroid stability:
(i) keep the structural fraction \(f_A\) small (typically \(f_A\lesssim 0.15\)),
(ii) ensure strong segregation between \(A\) and both \(B\) and \(C\) (large \(\chi_{AB}N\) and \(\chi_{AC}N\)),
and (iii) tune \(B\)--\(C\) incompatibility to be low-to-moderate for  \(f_C\sim0.3\), increasing toward moderate values as \(f_C\) grows.
In the next subsection, we use first-principles \(\chi\) calculations to determine which monomer choices can satisfy these requirements.

\subsection{Chemistry-level inverse design: monomer screening, candidate triblocks, and experimental validation}
\label{sec:results:chemistry}

\begin{figure*}[h!]
    \centering
    \includegraphics[width=1.0\linewidth]{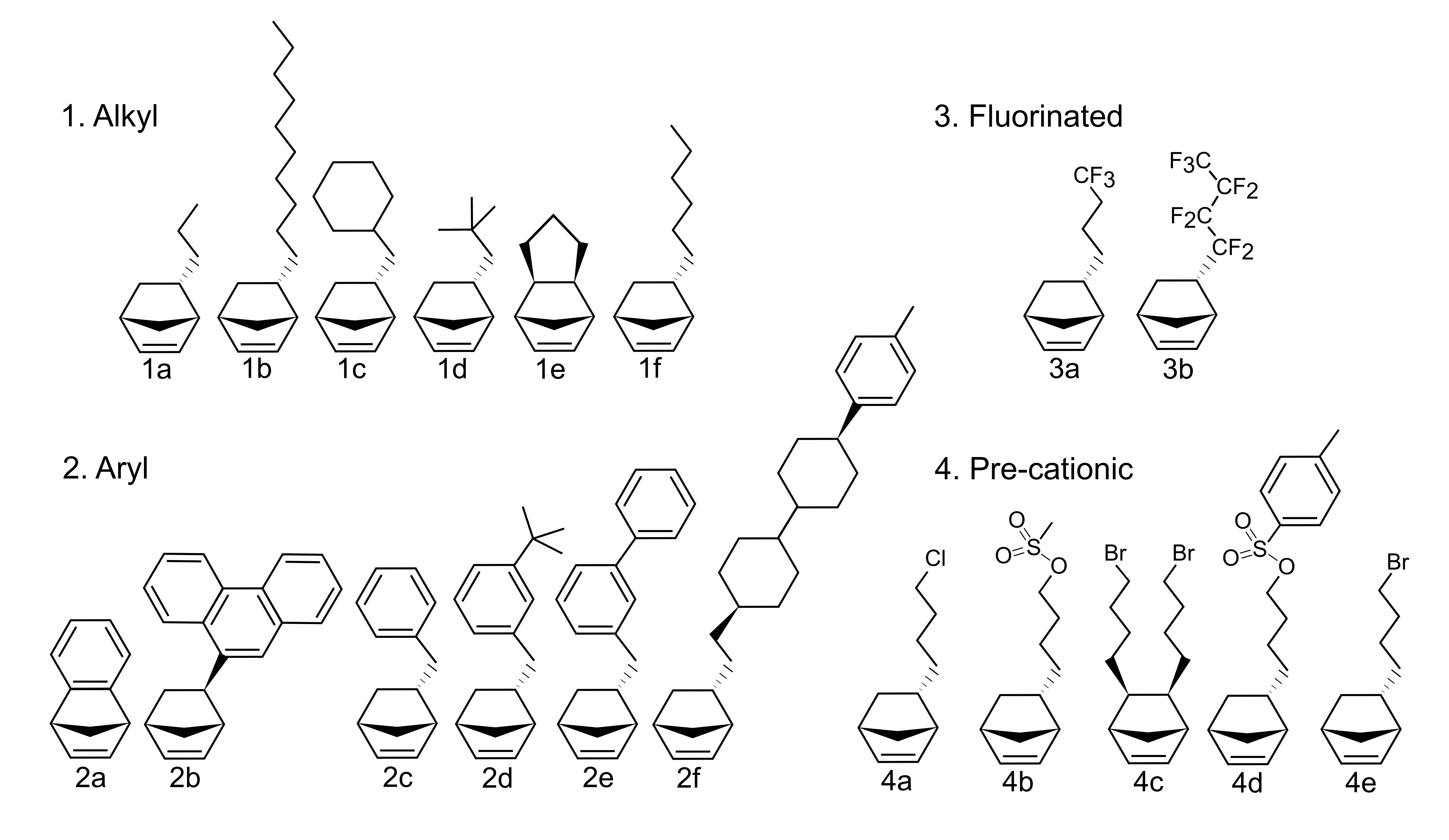}
    \caption{Candidate monomers used in the first-principles screening of triblock AEM chemistries. Categories 1--3 denote hydrophobic (structural) candidates for blocks \(A\) and \(B\). Category 4 denotes pre-cationic hydrophilic candidates for block \(C\), which are subsequently functionalized (cationized) for anion exchange membranes.}
    \label{fig:monomers}
\end{figure*}

We now close the loop from targeted morphology and SCFT-derived \(\chi,f\) recipes to concrete AEM chemistries. Using the first-principles DFT/COSMO-RS workflow described in the Supporting Information, we compute pairwise Flory--Huggins parameters for an assortment of candidate monomers and then assemble candidate ABC triblocks whose predicted \(\chi\) values (and feasible block fractions) fall inside the gyroid-stable regions we identified.

Figure~\ref{fig:monomers} summarizes the monomer library considered. We selected vinyl-addition poly(norbornene) as our polymer system to consider. This class of polymer has seen widespread use in AEMs due to its all-carbon base-stable backbone, good solvent processability, high glass transition temperature, the existence of polymerization catalysts with good functional group tolerance, and the ability to access well-defined block copolymers~\cite{mandal2019mz,mandal2019xn,mandal2020zo,selhorst2021rs,wang2023kd,yamashita2006aw,kim2015ss,borowski2026pt}. We chose a selection of candidate substituted norbornene monomers that we anticipated would be relatively straightforward to synthesize. For the hydrophobic monomers, we wanted to avoid functionalities that could degrade in the highly basic environment of an AEM or interfere with the polymerization catalyst, and so selected monomers with alkyl, aryl, or fluorocarbon side groups (categories 1-3, respectively). While the direct vinyl-addition polymerization of ionic monomers has been reported~\cite{hsu2023direct}, we anticipated that neutral polymers would be better suited to the development of ordered morphologies. We thus selected pre-cationic monomers which could be functionalized to give a cationic group after the morphology has been established.

We allow blocks \(A\) and \(B\) to be drawn from the hydrophobic candidate sets (categories 1--3), and block \(C\) to be drawn from the pre-cationic (eventually hydrophilic) candidates (category 4), consistent with the physical picture of a hydrated ion-conducting domain embedded in a hydrophobic support matrix \cite{macbeth2025triblock}. For each candidate pairing, we compute the relevant \(\chi_{\alpha\beta}\) values from DFT/COSMO-RS and convert them into \(\chi N\) values by specifying the degree of polymerization \(N\). Because SCFT morphology depends on the products \(\chi_{\alpha\beta}N\), this mapping enables an inverse-design step: for any candidate set of monomers and target morphology region in \(\chi N\)-space, we can estimate the \(N\) required for the chemistry to fall into that region.

Using the gyroid-stability recipe identified from SCFT (large \(\chi_{AB}N\) and \(\chi_{AC}N\) with low-to-moderate \(\chi_{BC}N\), and small \(f_A\)), we filter the combinatorial triblock space to those candidate chemistries consistent with these constraints. This screening yields \(\sim 30\) viable candidate triblocks within the present monomer library.

\begin{figure*}[h!]
    \centering
    \includegraphics[width=1.0\linewidth]{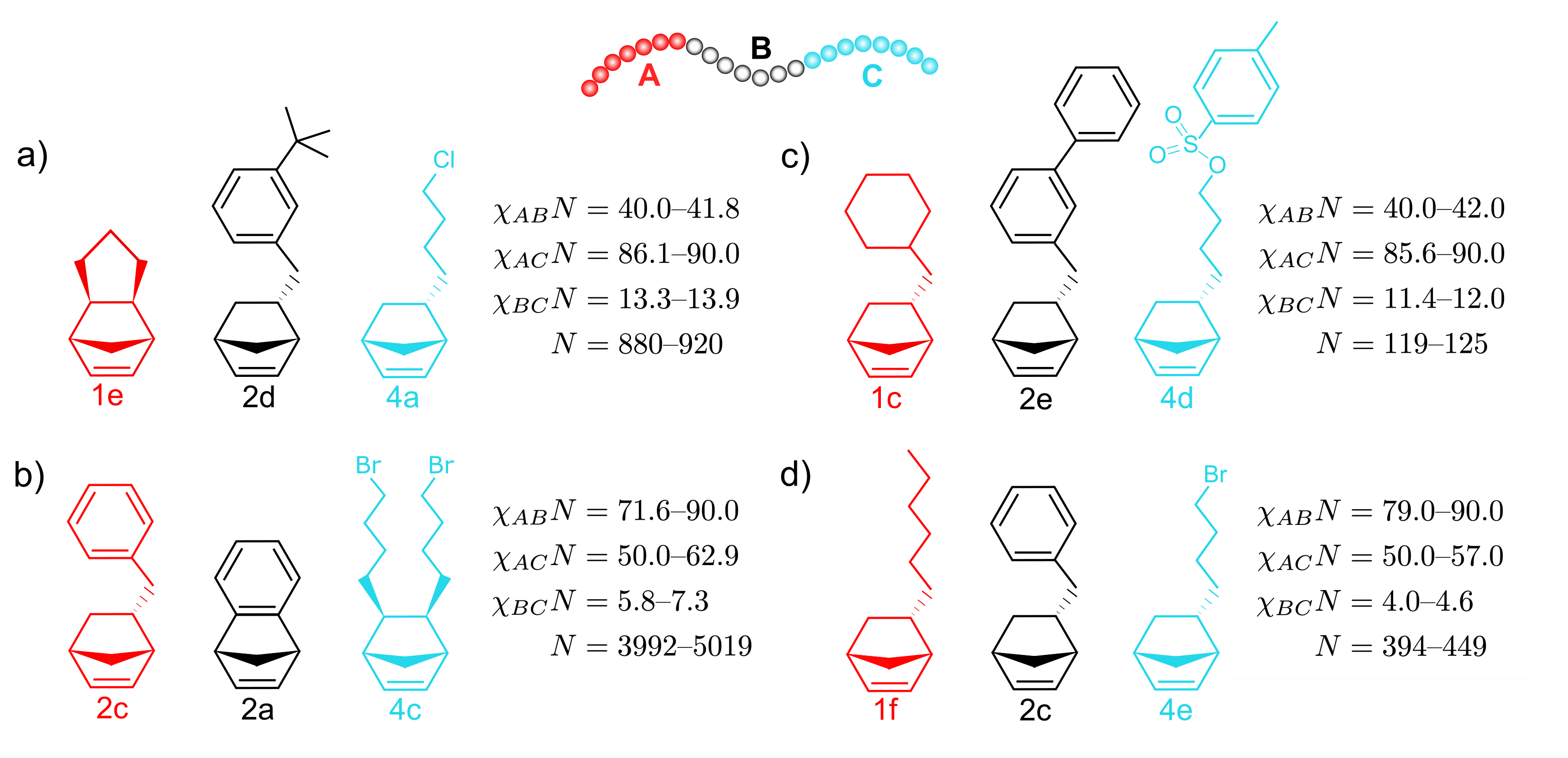}
    \caption{Representative candidate ABC triblock terpolymers identified by first-principles \(\chi\) screening, grouped by the choice of pre-cationic hydrophilic block (panel labels a--d correspond to distinct category-4 monomers). For each candidate triblock, annotations indicate the predicted ranges of \(\chi N\) required to place the system in the gyroid-stable region of SCFT phase space, together with the corresponding range of the predicted degree of polymerization \(N\). Candidates not shown here are available in the associated GitHub repository.}
    \label{fig:triblock_candidates}
\end{figure*}

Figure~\ref{fig:triblock_candidates} presents a representative subset of these candidates, showing one group per viable pre-cationic (block \(C\)) choice (panels (a)--(d)). Each panel reports the predicted \(\chi\!\cdot\! N\) ranges required to achieve gyroid stability and the associated degree of polymerization \(N\) needed to reach that \(\chi\!\cdot\! N\) regime. Two trends stand out. First, within the present monomer library, candidate chemistries most naturally populate gyroid-stable regions at moderate conductive fractions \(f_C \approx 0.30\)--0.35, whereas achieving gyroid stability at larger \(f_C\) would require larger \(\chi_{BC}N\) than is readily produced by the current candidates, suggesting that additional monomer motifs may be needed to access high-\(f_C\) gyroids while maintaining mechanical integrity. Second, the predicted \(N\) values fall in an experimentally realistic range for high-molecular-weight triblocks.

Most importantly, our workflow reproduces key experimental observations for the triblock chemistry studied in \cite{macbeth2025triblock}. In particular, the experimentally examined triblock (highlighted in Fig.~\ref{fig:triblock_candidates}(d)) exhibits a gyroid morphology at small \(f_A\), consistent with the SCFT-based phase-map trend in Fig.~\ref{fig:phase_diagram} and with our identification of low \(f_A\) as a prerequisite for robust bicontinuous stability. Moreover, the experimentally reported polymer had \(N \approx 500\) \cite{macbeth2025triblock}, while our predicted degree of polymerization range for gyroid stability is \(N=394-449\) for the corresponding chemistry and parameter regime in Fig.~\ref{fig:triblock_candidates}(d), representing good quantitative agreement given the possible uncertainties in \(\chi\) estimation and in mapping oligomer-based calculations to polymer-scale behavior.

\begin{figure}[h!]
    \centering
    \includegraphics[width=0.5\linewidth]{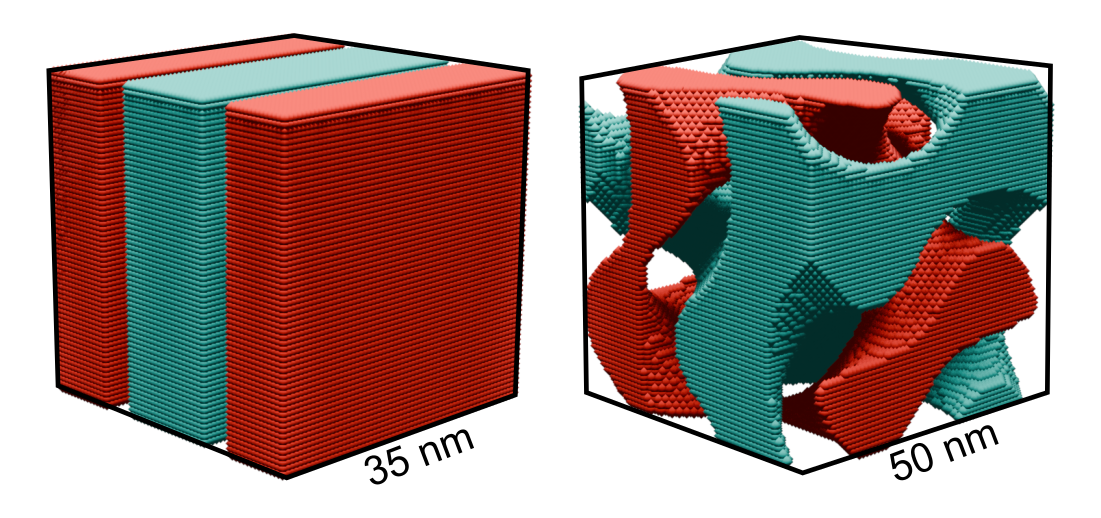}
    \caption{
    Physical length-scale estimates for SCFT-calculated triblock copolymer morphologies. The A block is shown in red, the C block is shown in teal, and the B block is transparent. The lamellar morphology (left) is shown for an experimentally lamellar composition~\cite{macbeth2025triblock}, \(f_A=0.45\) and \(f_C=0.35\), while the gyroid morphology (right) is shown for an experimentally gyroid composition \(f_A=0.20\) and \(f_C=0.35\). Details of the conversion from SCFT units to nanometers are given in the Supporting Information.
    }
    \label{fig:membranes}
\end{figure}

As shown in Fig.~\ref{fig:membranes}, the SCFT-predicted morphologies also yield physical length scales in quantitative agreement with experiment after converting from units of \(R_g\) to nanometers using the procedure described in the Supporting Information. For the experimentally gyroid composition, \(f_A=0.20\) and \(f_C=0.35\), the predicted unit-cell size is approximately \(50\,\text{nm}\), matching the characteristic gyroid periodicity observed in \cite{macbeth2025triblock}. For the experimentally lamellar composition, \(f_A=0.45\) and \(f_C=0.35\), the predicted lamellar period is \(35\,\text{nm}\), also in close agreement with the experimental spacing \cite{macbeth2025triblock}. Thus, the SCFT/COSMO-RS workflow captures not only the observed morphology trends, but also the corresponding nanoscale dimensions with reasonable quantitative accuracy.

In summary, the combined evidence from (i) rigorous cross-property bounds, homogenization, and topology optimization, (ii) large-scale SCFT phase mapping with uncertainty-aware machine learning for interpolation, and (iii) first-principles \(\chi\) screening of candidate monomers supports a coherent inverse-design conclusion: bicontinuous triply periodic minimal-surface (TPMS) morphologies---most notably gyroid---are near-optimal for simultaneously enabling hydroxide transport and mechanical rigidity, occupy broad and robust stability regions at small \(f_A\) with strong \(A\)--\(B\) and \(A\)--\(C\) segregation, and can be achieved by experimentally relevant triblock chemistries in the same parameter regimes where gyroid morphologies are observed \cite{macbeth2025triblock}.

\section{Conclusion}
We have presented a predictive, first-principles multiscale framework for \emph{inverse designing} triblock AEMs by working backward from identifying optimal morphologies to quantum chemistry. At the morphology level, rigorous cross-property bounds together with extensive topology optimization show that bicontinuous networks lie on the best attainable frontier of simultaneous effective conductivity $\sigma^\star$ and shear modulus $\mu^\star$, whereas lamellae are systematically suboptimal at identical conductive volume fraction. These results suggest that gyroid-like triply periodic minimal-surface (TPMS) microstructures offer a favorable trade-off between transport and mechanical strength. The hydrated phase provides continuous transport pathways in all three dimensions, while the hydrophobic matrix forms a percolating network that carries the load.

Guided by this target, large-scale SCFT phase mapping in the five-dimensional ABC design space reveals compact stability rules for accessing robust gyroid regions. In particular, gyroid stability is promoted by small structural-block fraction $f_A$, strong segregation between $A$ and both $B$ and $C$ (large $\chi_{AB}N$ and $\chi_{AC}N$), and a tuned $B$--$C$ incompatibility that is low-to-moderate at intermediate $f_C$ and shifts toward more moderate values as $f_C$ increases. We then close the loop to chemistry by computing $\chi_{\alpha\beta}$ from DFT/COSMO--RS without empirical fitting and then screening candidate monomer sets and degrees of polymerization $N$ that place materials within these gyroid-stable regions. Importantly, the resulting predictions are consistent with experimental observations for recently synthesized triblock AEMs, including the observed preference for gyroid over lamellae and quantitatively reasonable molecular-weight requirements for gyroid formation. 

Overall, the agreement with experiment supports the main message of this work: combining morphology-level performance targets with first-principles thermodynamics enables a practical inverse-design route for AEMs, reducing reliance on empirical trial-and-error and providing a foundation for proposing new chemistries and architectures that realize near-optimal transport--mechanics trade-offs.

\section*{Data and Code Availability}
The code and data used in this work are available at https://github.com/jt577/multiscale-AEM-data.

\section*{Acknowledgements}
The authors thank Peter Frazier and Peter Hall for the useful discussions. This work was mainly supported by the Center for Alkaline-Based Energy Solutions (CABES), part of the Energy Frontier Research Center (EFRC) program supported by the U.S. Department of Energy, under grant DE-SC-0019445. Ethan Flanagan was supported in part by the Cornell Atkinson Center for Sustainability.



\printbibliography

\section*{Supporting Information}

\subsection*{First-principles Flory--Huggins interaction parameters}
\label{sec:methods:chi}

\begin{figure}[tb]
  \centering
  \includegraphics[width=0.45\columnwidth]{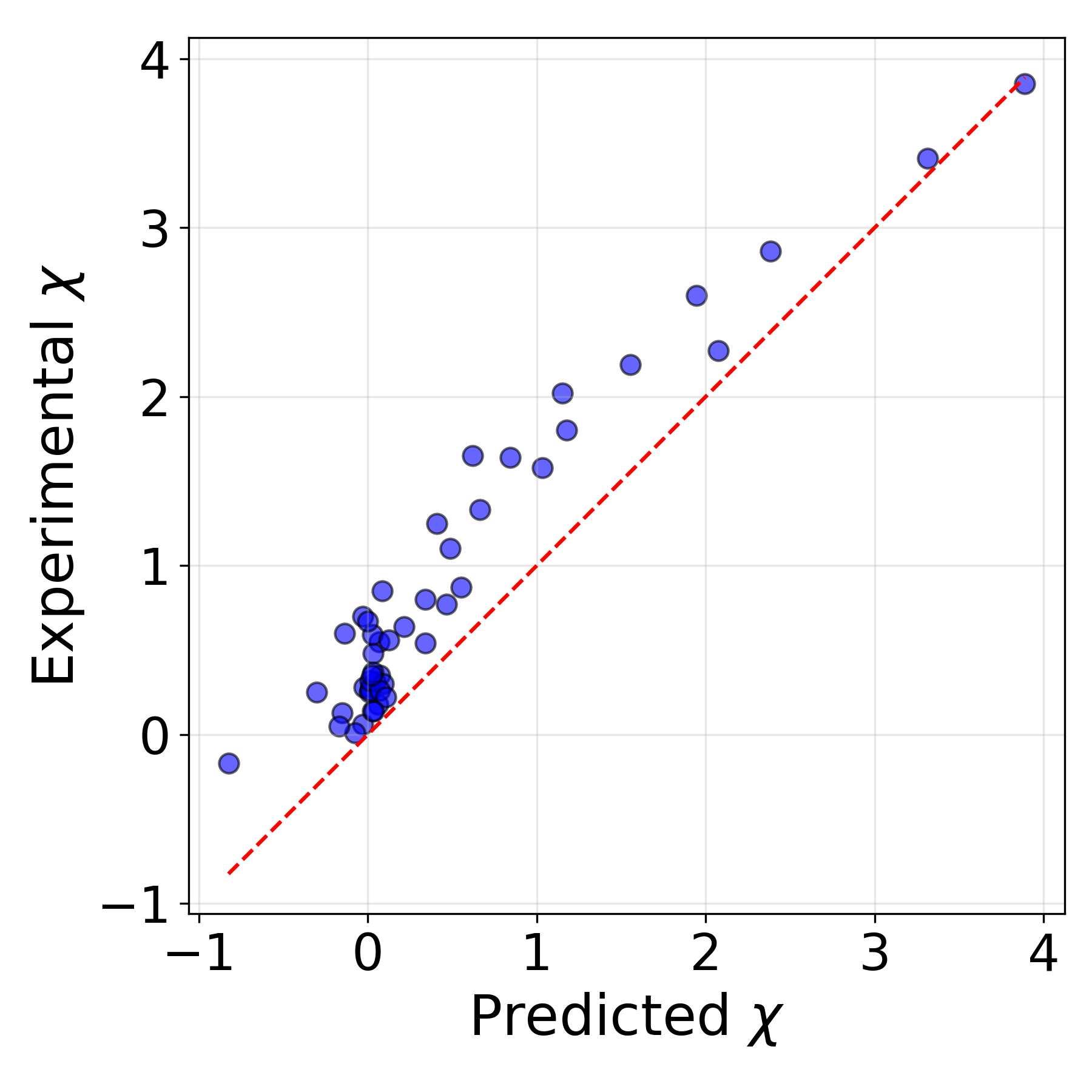}
  \caption{Predicted vs.\ experimental Flory--Huggins parameters \(\chi\) for homopolymer--solvent systems in the infinitely dilute solvent limit. The red dashed line indicates perfect agreement. Experimental values are taken from \cite{orwoll2007chi}.}
  \label{fig: chi}
\end{figure}

We compute pairwise Flory--Huggins parameters \(\chi_{\alpha\beta}\) using a DFT/COSMO-RS workflow that requires no empirical fitting. Candidate monomers are first built and geometry-optimized in Avogadro \cite{hanwell2012avogadro}. Polymer blocks are represented by short oligomers (typically four repeat units) following established practice for COSMO-RS-based polymer thermodynamics \cite{klamt2014polysolu}. For each species \(\alpha\), we perform single-point solvated DFT calculations with the CPCM solvation model in ORCA \cite{neese2012orca} to obtain COSMO surface charge distributions. These \(\sigma\)-profiles are processed by openCOSMORSpy \cite{gerlach2022cosmors} to evaluate the COSMO-RS residual free energy \(f_{\mathrm{COSMO}}(\boldsymbol{\phi})\) and the corresponding residual chemical potentials
\begin{equation}
    \mu_\alpha(\boldsymbol{\phi}) = \frac{\partial f_{\mathrm{COSMO}}(\boldsymbol{\phi})}{\partial \phi_\alpha},
\end{equation}
for a set of mixture compositions \(\boldsymbol{\phi}_i=\{\phi_{\alpha,i}\}\). Here \(\phi_\alpha\) denotes volume fraction. openCOSMORSpy natively uses mole fractions \(x_\alpha\), which we convert to volume fractions via
\begin{equation}
    \phi_\alpha = \frac{x_\alpha v_\alpha}{\sum_\beta x_\beta v_\beta},
\end{equation}
where \(v_\alpha\) is the CPCM cavity volume reported for species \(\alpha\).

To extract \(\chi_{\alpha\beta}\) from the COSMO-RS outputs, we exploit the linear relation between the (Flory--Huggins) mixing free energy and \(\chi\) in the mean-field regime \cite{fredrickson2006equilibrium}. Specifically, we fit the residual chemical potentials to the linear model
\begin{equation}
\mu_\alpha(\boldsymbol{\phi}_i) = \sum_{\beta}\chi_{\alpha\beta}\phi_{\beta,i},
\label{eq: chiFit}
\end{equation}
using least squares over the sampled compositions \(\{\boldsymbol{\phi}_i\}\). The resulting symmetric \(\chi_{\alpha\beta}\) matrix is then used as input to SCFT after multiplication by the degree of polymerization \(N\), since morphology is controlled by the products \(\chi_{\alpha\beta}N\) \cite{fredrickson2006equilibrium}.

To validate the DFT/COSMO-RS extraction procedure, we applied it to a set of benchmark homopolymer--solvent pairs in the infinitely dilute solvent limit. The polymers include polybutadiene, polychloroprene, polydimethylsiloxane, polyepichlorohydrin, polystyrene, and polyvinylacetate; the solvents include acetone, acetonitrile, benzene, chloroform, cyclohexane, ethanol, methanol, THF, and toluene over a range of temperatures. Figure~\ref{fig: chi} compares predicted \(\chi\) values to experiment \cite{orwoll2007chi}, showing strong correlation and only modest systematic underprediction, consistent with prior experience for COSMO-RS-based \(\chi\) estimation \cite{klamt2014polysolu}.

\subsection*{Polymer self-consistent field theory (SCFT) database}
\label{sec:methods:scft}

We predict equilibrium morphologies and free energies using polymer SCFT \cite{fredrickson2006equilibrium}. Our implementation uses the pseudospectral method for solving the modified diffusion equations, combined with iterative field updates using a linear-mixing scheme to enforce self-consistency. Unit-cell degrees of freedom are relaxed using the variable-cell perturbation framework of Tyler \cite{tyler2003varunitcell}. Unless otherwise noted, calculations use a \(32\times 32\times 32\) real-space grid and are converged until changes in the dimensionless SCFT free energy fall below \(3\times 10^{-3}\), which we find sufficient for robust phase discrimination within the parameter ranges considered.

ABC triblock copolymers are parameterized by three block fractions \((f_A,f_B,f_C)\) with \(f_A+f_B+f_C=1\), and three interaction parameters \((\chi_{AB},\chi_{AC},\chi_{BC})\), yielding a five-dimensional design space when expressed as \((\chi_{AB}N,\chi_{AC}N,\chi_{BC}N,f_A,f_C)\) with \(f_B=1-f_A-f_C\). Exhaustively mapping phase stability on a dense grid in five dimensions is intractable; instead, we focus on a broad ``non-frustrated'' subregion motivated by AEM triblocks in \cite{macbeth2025triblock}. In particular, we sample
\begin{align}
    \chi_{AB}N &\in [10,80], \\
    \chi_{AC}N &\in [10,80], \\
    \chi_{BC}N &\in [10,40],
\end{align}
subject to the constraint \(\chi_{AB}N,\chi_{AC}N > \chi_{BC}N\), and block fractions
\begin{equation}
    f_C \in [0.3,0.5], \
    f_A \in [0.1, 1-f_C-0.1], \
    f_B=1-f_A-f_C.
\end{equation}
This choice reflects the physical expectation that the hydrophilic block \(C\) must occupy a substantial fraction to sustain ionic transport, while its interaction with block \(B\) is comparatively weaker than its incompatibility with the structural block \(A\) \cite{macbeth2025triblock}.

At each sampled point in parameter space we evaluate the SCFT free energy of six morphologies commonly encountered in triblock systems \cite{fredrickson2006equilibrium, arora2016scft}: hexagonal cylinders, BCC spheres, gyroid, lamellae, O70, and diamond. Each morphology is initialized from a known template configuration in Fourier space. To reduce bias from high-frequency artifacts and to allow unit-cell relaxation to discover lower-energy variants, we apply low-pass Fourier filtering to the initial fields and use a consistent initial unit-cell scale across morphologies.

Because SCFT iterations initialized from one morphology can occasionally converge to a different morphology (especially near phase boundaries), we automatically screen converged solutions using a Fourier-domain similarity metric between the converged density field and the intended template. Runs that fail this similarity test are excluded from the corresponding morphology dataset. This filtering prevents contamination of the free-energy regressors by mislabeled solutions and improves phase classification reliability.

\subsection*{Gaussian-process surrogate models for free energies and phase classification}
\label{sec:methods:gp}

\begin{figure*}[!tb]
    \centering
    \includegraphics[width=0.99\linewidth]{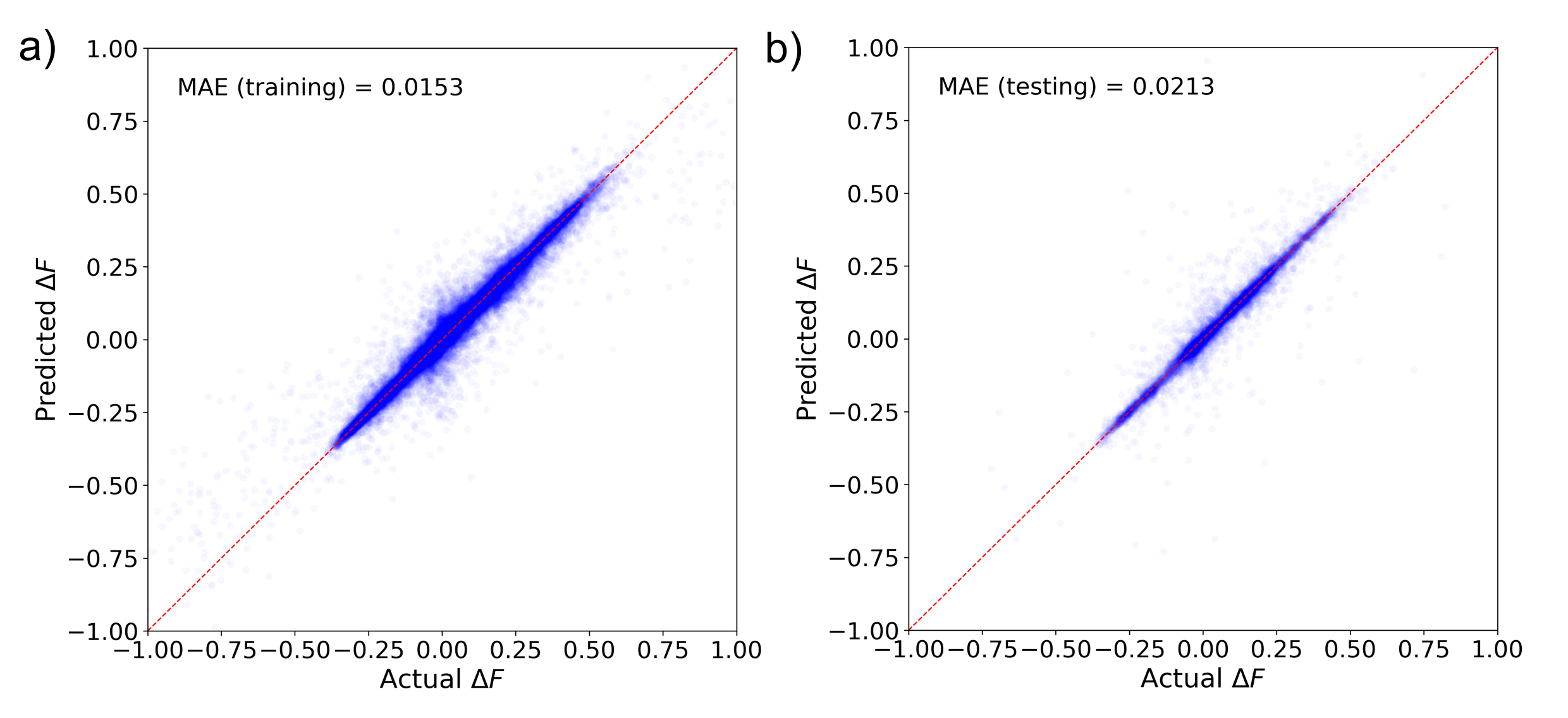}
    \caption{Gaussian-process (GP) surrogate accuracy for SCFT free energies. The quantity \(\Delta F\) denotes the \emph{free-energy differences} between all possible pairs of morphologies (e.g., \(F_{\mathrm{G}}-F_{\mathrm{O70}}\)), which directly measures the ability to distinguish phases at a given point in parameter space. The plots show the actual versus predicted free energy differences on the (a) training data and (b) test data.}
    \label{fig:GP_errors}
\end{figure*}

We construct uncertainty-aware phase maps by fitting Gaussian-process (GP) regressors to the SCFT free-energy data. Using the curated SCFT database, we train one GP model per morphology, each mapping the five-dimensional input vector \((\chi_{AB}N,\chi_{AC}N,\chi_{BC}N,f_A,f_C)\) to the corresponding converged free energy \(F_m\) for morphology \(m\). The database comprises over 50,000 SCFT calculations, distributed approximately evenly across morphologies (about 8,500 runs per morphology). Each GP is trained with a \(90/10\) train/test split.

Because phase identification depends primarily on \emph{relative} free energies, we assess surrogate accuracy on free-energy differences between morphologies $\Delta F$. Figure~\ref{fig:GP_errors} shows that \(\Delta F\) is typically \(\sim 0.01\)--\(0.02\) (in SCFT free-energy units) on held-out test data, indicating that the surrogates resolve the energetic ordering of phases with sufficient accuracy to map stability regions throughout the domain.

At any point in parameter space, we evaluate all six GP models to obtain predicted means and standard deviations \(\{(\mu_m,\sigma_m)\}\). The predicted equilibrium phase is taken as the morphology \(m^\star\) with the smallest predicted mean free energy \(\mu_m\). To identify regions where this assignment is robust, we compare the best and second-best phases using their predicted uncertainties; specifically, we label a point as ``high-confidence'' when the upper uncertainty bound of the best phase lies below the lower uncertainty bound of the runner-up by a fixed margin (chosen as \(0.025\) free-energy units for this work). This criterion suppresses spurious boundary features arising from surrogate uncertainty and isolates regions where the stability of a phase is well-resolved by the available SCFT data.

\subsection*{Conversion of SCFT length scales to physical units}
\label{sec:methods:lengthscale}

SCFT determines equilibrium unit-cell dimensions in dimensionless units set by the polymer radius of gyration,
\begin{equation}
    R_g = \ell_p \sqrt{N_p/6},
\end{equation}
where \(\ell_p\) is the persistence length and \(N_p\) is the number of persistence lengths along the chain. To convert SCFT unit-cell dimensions to nanometers, we estimate the persistence length to be approximately 10 monomers~\cite{fredrickson2006equilibrium}. From Avogadro-relaxed structures of the monomers studied in Ref.~\cite{macbeth2025triblock}, we estimate an average monomer length of \(2.4\,\text{\AA}\) along the chain direction. Thus, one persistence length corresponds to \(\ell_p=2.4\,\text{nm}\).

Using the experimental degree of polymerization \(N=500\) from Ref.~\cite{macbeth2025triblock}, this gives \(N_p=50\) and therefore
\begin{equation}
    R_g \simeq 2.4\,\text{nm}\sqrt{50/6}
    \simeq 6.93\,\text{nm}.
\end{equation}
The physical unit-cell length is then obtained by multiplying the dimensionless SCFT unit-cell length by this value of \(R_g\). For the gyroid composition considered in the main text, the SCFT unit-cell length is approximately \(7R_g\), giving \(\sim 50\,\text{nm}\). For the lamellar composition, the lamellar period is approximately \(5R_g\), giving \(\sim 35\,\text{nm}\).

\end{document}